\documentclass[11pt]{article}
\usepackage{cite}
\usepackage{amsmath,amsfonts,amssymb}
\usepackage[small,bf,hang]{caption}
\usepackage{slashed}
\usepackage{color}

\usepackage{extarrows}
\usepackage{hyperref}

\usepackage{geometry}
\usepackage{parskip} 

\def\hybrid{
        \topmargin -20pt
        \oddsidemargin 0pt
        \headheight 0pt \headsep 0pt
        \textwidth 6.25in 
        \textheight 9.5in 
        \marginparwidth .875in
        \parskip 5pt plus 1pt \jot = 1.5ex}

\hybrid

 \csname
@addtoreset\endcsname{equation}{section}

\def\moth{\mathsurround=0pt}
\newdimen\zo \zo=0pt

\def\tick{\leaders\hrule height 0.5ex depth 0pt \hskip 0.5pt}
\def\upboxfill{$\moth \setbox\zo\hbox{\tick}%
  \hskip 3pt\hbox to 0pt{$\tick$\hss}\hrulefill \hbox to 7.5pt{$\tick$\hss}$}

\def\dtick{\leaders\hrule height .34pt depth 0.5ex \hskip 0.5pt}
\def\downboxfill{$\moth \setbox\zo\hbox{\dtick}%
  \hskip 2pt\hbox to 0pt{$\dtick$\hss}\hrulefill \hbox to 2pt{$\dtick$\hss}$}

\def\bec{\begin{center}}
\def\ec{\end{center}}

\def\be{\begin{equation}}
\def\ee{\end{equation}}
\def\bea{\begin{eqnarray}}
\def\eea{\end{eqnarray}}
\def\ba{\begin{array}}
\def\ea{\end{array}}

\def\ket#1{|#1\rangle}

\begin{document}

\begin{titlepage}
\rightline{}
{\rightline {December 2026}}
\begin{center}
\vskip 1.5cm
 {\Large \bf{   
Transcendental Double Field Theory:  $ \alpha'^{\,3}\,\zeta(3)$ } }
\vskip 1.7cm

{\large\bf {Olaf Hohm$^\dag$, Diego Marques$^*$ and  Agustina Pereyra-Grau$^*$}}
\vskip 1cm

$^\dag$ {\it   Institute for Physics, Humboldt University Berlin,\\
 Zum Gro\ss en Windkanal 6, D-12489 Berlin, Germany}\\
 
\vskip .3cm

$^*$ {\it   Instituto de Astronom\'ia y F\'isica del Espacio, \\
 Ciudad Universitaria, Pabell\'on IAFE, CABA 1428, Argentina}\\

 \vskip .3cm

$^*$ {\it  Departamento de F\'isica, Universidad de Buenos Aires, \\
\vskip .1cm
 Ciudad Universitaria, Pabell\'on 1, CABA 1428, Argentina}\\

\vskip .4cm

ohohm@physik.hu-berlin.de, \{diegomarques, apereyragrau\}@iafe.uba.ar

\vskip .4cm

\end{center}

\bigskip\bigskip
\begin{center} 
\textbf{Abstract}

\end{center} 
\begin{quote}  

We report on an AI-generated construction of a generalized metric formulation of double field theory 
for the universal $\alpha'^{\,3}$  corrections of string theory  
with transcendental coefficient $\zeta(3)$.

\end{quote} 
\vfill
\setcounter{footnote}{0}
\end{titlepage}

\section{Introduction}

String theory is the only known quantum theory that has a UV-finite perturbation theory 
and contains general relativity in its low-energy limit, thus defining a theory of quantum gravity. 
However, classical string theory features, in addition to  
the two-derivative action of Einstein's theory, an infinite tower of 
higher-derivative corrections governed by the (inverse) string tension $\alpha'$ \cite{GrossWitten,Gross:1986mw,Grisaru:1986px,Freeman:1986zh}. 
The precise $\alpha'$ corrections depend on the string theory considered, but for the NS-NS sector universally they contain, in addition to 
the two-derivative action for metric, antisymmetric tensor (B-field) and scalar dilaton, $\alpha'^3$ 
corrections including four powers of the Riemann tensor. In contrast to the lower-order $\alpha'$ corrections
that arise for some string theories, the $\alpha'^3$ corrections have a 
coefficient proportional to the transcendental number $\zeta(3)$ and thus have a quite different character. 
The action for the metric reads 
 \be\label{alpharimecubeeee}
  S= \int d^Dx \sqrt{g}e^{-2\phi} \Big( R + \gamma\, (t_8)^{\mu_1\ldots \mu_8} (t_8)^{\nu_1\ldots \nu_8}
  R_{\mu_1\mu_2\nu_1\nu_2}R_{\mu_3\mu_4\nu_3\nu_4}R_{\mu_5\mu_6\nu_5\nu_6}R_{\mu_7\mu_8\nu_7\nu_8}+\cdots \Big)   \,, 
 \ee
where $\gamma=\zeta(3)\,\alpha'^{\,3}/(3\cdot 2^{11})$, and $t_8$ denotes the tensor appearing in the corresponding (tree-level) 
four-point string amplitude at this order, normalized such that $t_8F^4=24\,{\rm tr}F^4-6\,({\rm tr}F^2)^2$ for an antisymmetric 
matrix $F$. The ellipsis includes, in particular, $\frac{1}{8}\epsilon_{10}\epsilon_{10}R^4$, which starts at fifth order in fluctuations. 
We use the conventions of \cite{Tseytlin:2000sf}, with mostly-plus signature, in which the two-derivative part reads 
$R+4(\partial\phi)^2-\frac{1}{12}H^2$.   
Remarkably, the complete $\alpha'^3$ corrections for the NS-NS sector were only determined a few years ago \cite{Garousi}; 
the action including all Ramond-Ramond fields was completed in \cite{Herderschee:2026aub} while we 
were in the process of finalizing this letter.

In this letter we report on an AI-generated\footnote{We used in particular Anthropic's Claude Code.} 
construction of a ``transcendental'' double field theory for the universal 
$\alpha'^3$ corrections of the NS-NS sector. Double field theory (DFT) denotes a formulation of the classical string action in terms of a 
doubled spacetime that renders the $O(D,D)$ T-duality group manifest, where $D$ denotes the total number of spacetime dimensions 
\cite{Siegel:1993xq,Siegel:1993th,Hull:2009mi,Hull:2009zb,Hohm:2010jy,Hohm:2010pp}. 
More precisely, the doubled dimensions are physical along toroidal dimensions, where the additional 
coordinate dependence encodes the so-called winding modes of string theory. However, one can also write a background independent 
DFT with such doubled coordinates that is valid for arbitrary string backgrounds, in which case the new coordinates play an auxiliary role needed to 
render $O(D,D)$ manifest, somewhat analogous to the use of superspace in order to make supersymmetry 
manifest. 
Given a DFT formulation, it follows at once that upon dimensional reduction along $d$ dimensions the string actions 
admit an $O(d,d,\mathbb{R})$ invariance, a property that is known to hold to all orders in $\alpha'$ \cite{Sen:1991zi,Hohm:2014sxa}. 
Thus, DFT formulations are expected to exist to all orders in $\alpha'$. In fact, at least the perturbative background dependent  
DFT around flat space can in principle be derived from closed string field theory to any order in $\alpha'$ 
 \cite{Kugo:1992md,Zwiebach:1992ie}, as done in \cite{Hull:2009mi} to zeroth order 
 and in \cite{Hohm:2014xsa} to  first order in $\alpha'$.

Even though the existence of a perturbative DFT is thus guaranteed on general string-theoretic grounds, 
there are no-go results for the $\alpha'^3\zeta(3)$ corrections 
that have been interpreted as implying a fundamental obstruction to a DFT formulation of these corrections \cite{Hronek:2020xxi,Hsia:2024kpi}. While \cite{Hronek:2020xxi} claims a no-go theorem for a particular DFT formalism, known as the flux formulation, it leaves the possibility of other DFT formulations open. The no-go result in \cite{Hsia:2024kpi}  
instead appears to be 
in direct contradiction with our results here.   
We start from the perturbative formulation on flat space that must exist, 
and let an AI system construct the DFT action by a Noether procedure. More precisely, we begin by constructing the action to 
quartic and quintic order in fields, which is the order at which 
the no-go results of \cite{Hronek:2020xxi,Hsia:2024kpi} arise.

We then seek a background independent formulation that is valid to all orders in fluctuations and find such a formulation 
in terms of the generalized metric. The generalized metric unifies the metric $g_{\mu\nu}$ and antisymmetric tensor 
$b_{\mu\nu}$ and is given by the $O(D,D)$-valued matrix 
 \be\label{geneMetricIntro} 
{\cal H}_{MN}=\begin{pmatrix}
g^{\mu\nu} & - g^{\mu\rho}\, b_{\rho\nu}\\[4pt]
b_{\mu\rho}\,g^{\rho\nu} & g_{\mu\nu}-b_{\mu\rho}\,g^{\rho\sigma}\,b_{\sigma\nu}
\end{pmatrix}\;,
\qquad
\eta_{MN}=\begin{pmatrix}0&\delta^\mu{}_\nu\\ \delta_\mu{}^\nu&0\end{pmatrix}\;, 
 \ee
where we also displayed the $O(D,D)$ invariant metric $\eta_{MN}$, and $M,N,\ldots = 1,\ldots, 2D$. 
Furthermore, the diffeomorphisms of general relativity and the B-field gauge transformations are unified 
into generalized diffeomorphisms with gauge parameter $\xi^M$ acting as 
 \be\label{genmetrgauge} 
  \delta_{\xi}{\cal H}_{MN} = \xi^K\partial_K{\cal H}_{MN} + K_{M}{}^{K} {\cal H}_{KN} +   K_{N}{}^{K} {\cal H}_{MK}\;, \qquad 
  K_{MN}:=\partial_{M}\xi_N - \partial_N\xi_M\;, 
 \ee
where $\partial_M=(\tilde{\partial}^{\mu}, \partial_{\mu})$ are the derivatives corresponding to the doubled coordinates, 
and $O(D,D)$ indices are raised and lowered with $\eta_{MN}$ and its inverse $\eta^{MN}$. Upon inserting (\ref{geneMetricIntro}), 
decomposing $\xi^{M}= (\tilde{\xi}_{\mu}, \xi^{\mu})$ 
and setting $\tilde{\partial}^{\mu}=0$, the above encodes infinitesimal 
diffeomorphisms $x^{\mu}\rightarrow x^{\mu} - \xi^{\mu}$ 
and B-field gauge transformations $\delta b_{\mu\nu}=\partial_{\mu}\tilde{\xi}_{\nu}-\partial_{\nu}\tilde{\xi}_{\mu}$.  
Throughout this letter all fields and gauge parameters are subject to the strong constraint, 
$\partial^M\partial_M A=0$ and $\partial^M A\,\partial_M B=0$ for arbitrary $A$ and $B$ \cite{Hohm:2010jy}, which is solved by $\tilde{\partial}^{\mu}=0$.

In terms of the gravity fields $g_{\mu\nu}$, $b_{\mu\nu}$ and $\phi$ with standard gauge transformations, the T-duality transformations receive 
$\alpha'$ corrections \cite{Hohm:2014xsa,Meissner:1996sa,Codina:2020kvj}, 
but the results reported here imply that for the $\alpha^{\prime \,3}\zeta(3)$ corrections 
there are field redefinitions that render the $O(D,D)$ transformations 
standard, so that the full theory can be expressed in terms of the generalized metric (\ref{geneMetricIntro}). 
The consequence is that the component fields $g_{\mu\nu}$ and $b_{\mu\nu}$ do not transform as tensors under 
conventional diffeomorphisms. Rather, one has to allow for $\alpha'$ deformations of the generalized diffeomorphisms of DFT, 
which is the basis of our Noether procedure. 
The existence of a proper generalized metric formulation comes as a surprise, since for the non-universal first-order $\alpha'$ corrections 
such a formulation is obstructed \cite{Hohm:2016lge,Hohm:2016yvc}, 
and a proper DFT requires a generalized frame formalism \cite{Marques:2015vua,Baron:2018lve,Baron:2020xel}.

\section{Perturbative Noether procedure}

We begin by fixing our conventions and defining the perturbation theory around flat space. The generalized metric (\ref{geneMetricIntro}) 
is subject to the constraint ${\cal H}_{MK}\eta^{KL}{\cal H}_{LN}=\eta_{MN}$. 
We will next expand the generalized metric around a constant 
background $H_{MN}$, which satisfies the analogous constraint. 
One can then define background projectors 
$P_M{}^{N} =\frac{1}{2}(\delta_M{}^{N} - {H}_M{}^{N})$ and $\bar{P}_M{}^{N} =\frac{1}{2}(\delta_M{}^{N} + {H}_M{}^{N})$ obeying 
$P^2=P$, $\bar{P}^{2}=\bar{P}$ and $P\bar{P}=\bar{P}P=0$. The background expansion then reads 
 \be
  {\cal H}_{MN}  =  H_{MN} + h_{\underline{M}\bar{N}} + h_{\underline{N}\bar{M}} + \cdots\;,   
 \ee
where we defined projected indices $V_{\underline{M}}=P_{M}{}^{N}V_N$, etc., so that in particular 
$\bar{P}_{M}{}^{N}h_{\underline{N}\bar{K}}=0={P}_{M}{}^{N}h_{\underline{K}\bar{N}}$. Thus, the fluctuations are constrained, 
and the number of independent components is that of a general $D\times D$ matrix. 
The generalized metric fluctuation $h_{\underline{M}\bar{N}}$ is essentially the field variable of string field theory 
that encodes the spin-2 and Kalb-Ramond fields. This can be seen by introducing a constant frame $E_A{}^{M}$, with $A=(a,\bar{a})$, 
for the background generalized metric 
and writing the string field as 
 \be 
  \ket{\psi}  =  h_{\underline{M}\bar{N}}(K)\, E_{a}{}^{M} E_{\bar{b}}{}^{N}\, \alpha^a_{-1} \, \bar{\alpha}^{\bar{b}}_{-1}\ket{K}+\cdots\;, 
 \ee
where $\alpha$ and $\bar{\alpha}$ are the left- and right-moving oscillators of the string worldsheet, 
$K$ are the doubled momenta of the torus, and $\ket{K}$ is a suitable state of the worldsheet Hilbert space. 
In addition, in  DFT the dilaton enters in the duality invariant combination $e^{-2d}:=\sqrt{g}e^{-2\phi}$, 
whose gauge transformations are 
 \be
  \delta_{\xi}\big(e^{-2d}\big) = \partial_N\big(\xi^N e^{-2d}\big)\qquad \Leftrightarrow \qquad 
  \delta_{\xi}d = \xi^{N}\partial_N d - \frac{1}{2}\partial_N\xi^{N}\;. 
 \ee
The gauge transformations (\ref{genmetrgauge}) imply the following first-order (inhomogeneous) gauge transformations of 
the fluctuations: 
 \be\label{gaugeforh} 
  \delta_{\xi}h_{\underline{M}\bar{N}} = 2K_{\underline{M}\bar{N}} = 2\big(\partial_{\underline{M}}\xi_{\bar{N}} - \partial_{\bar{N}}\xi_{\underline{M}}\big) +\cdots \;, 
 \ee
where the ellipsis denotes higher-order terms in the fields and in $\alpha'$. 
Similarly, the duality invariant dilaton, which we take to be expanded around a trivial background, transforms as 
 \be\label{gaugeforddd}
  \delta_{\xi}d = -\frac{1}{2}\partial_{\underline{N}}\xi^{\underline{N}} - \frac{1}{2}\partial_{\bar{N}}\xi^{\bar{N}}+\cdots\;.  
 \ee
These gauge variations are the starting point for our Noether procedure.

The difficulty in constructing a DFT action that extends (\ref{alpharimecubeeee}) is that 
there is no generalized Riemann tensor expressed solely in terms of the generalized metric and the duality invariant dilaton \cite{Hohm:2011si,Hohm:2012mf}, 
even though one can define a generalized Ricci tensor and scalar curvature in terms of these fields, which define  the two-derivative DFT \cite{Siegel:1993th,Hohm:2010pp}. 
While there is no non-linear Riemann tensor, it is straightforward to define a linear Riemann tensor that is gauge invariant under 
(\ref{gaugeforh}): 
 \be\label{generalizedRiemann} 
  {\cal R}_{\underline{M}\underline{N}\bar{K}\bar{L}} := \partial_{\underline{M}}\partial_{\bar{K}}h_{\underline{N}\bar{L}} 
  -\partial_{\underline{N}}\partial_{\bar{K}}h_{\underline{M}\bar{L}} +\partial_{\underline{N}}\partial_{\bar{L}}h_{\underline{M}\bar{K}} 
  -\partial_{\underline{M}}\partial_{\bar{L}}h_{\underline{N}\bar{K}} \;. 
 \ee
This fact implies that we can immediately write a quartic gauge invariant DFT action that extends 
(\ref{alpharimecubeeee}) by replacing the ordinary Riemann tensors by the generalized ones: 
 \be\label{quarticDFTalphaprime}  
  S_4 = \int d^{2D}X\,   (t_8)^{\underline{M}_1\ldots \underline{M}_8} (t_8)^{\bar{N}_1\ldots \bar{N}_8}
  {\cal R}_{\underline{M}_1\underline{M}_2\bar{N}_1\bar{N}_2}
  {\cal R}_{\underline{M}_3\underline{M}_4\bar{N}_3\bar{N}_4}
  {\cal R}_{\underline{M}_5\underline{M}_6\bar{N}_5\bar{N}_6}
  {\cal R}_{\underline{M}_7\underline{M}_8\bar{N}_7\bar{N}_8}  \;. 
 \ee

In order to extend (\ref{quarticDFTalphaprime}) to quintic and ultimately to all orders, we now make an ansatz 
for these couplings and possible deformations of the gauge transformations: 
\begin{equation}\label{action}
S=\int d^{2D}X\,\Big[\mathcal L_0+\gamma\,\big(L_4+L_5\big)\Big]\,,  
\end{equation}
where $\mathcal L_0$ denotes the two-derivative DFT \cite{Hohm:2010pp} expanded around the background, 
and $L_{4}$ denotes the Lagrangian defined by (\ref{quarticDFTalphaprime}). 
Upon setting $\tilde\partial^\mu=0$ and using orthonormal frames, (\ref{generalizedRiemann}) becomes 
${\cal R}_{ab\bar c\bar d}=-R_{abcd}$, the linearized Riemann tensor of the connection with torsion built from $g_{\mu\nu}+b_{\mu\nu}$, 
so that $L_4$ is the $t_8t_8R^4$ term of (\ref{alpharimecubeeee}) to quartic order, with the same normalization. 
We organize the gauge transformations according to powers of fields, 
$\delta_\xi=\delta^{(0)}_\xi+\delta^{(1)}_\xi+\cdots+\gamma\,\Delta_\xi$, 
where $\delta^{(0)}_\xi$ are the inhomogeneous transformations (\ref{gaugeforh}), (\ref{gaugeforddd}), 
$\delta^{(1)}_\xi$ are the terms linear in fields following from (\ref{genmetrgauge}), and so on. 
Moreover, $\Delta_\xi$ denotes higher-derivative deformations, which are expected to be needed. 
In fact, in general $L_4+L_5$ need not be gauge invariant by themselves but only up to the two-derivative field equations, 
in which case the non-vanishing gauge variation of the eight-derivative terms, which carries nine derivatives, 
can be cancelled with suitable $\Delta_\xi$ carrying seven derivatives (since the field equations supplement the 
remaining two derivatives).

Because $\delta^{(0)}L_4=0$ identically, the action $\mathcal L_0+\gamma L_4$ is invariant under the uncorrected transformations 
to quartic order in fields. We next make an ansatz for $L_5$ and for corrected gauge transformations as follows. 
$L_5$ is the most general $O(D,D)$ invariant quintic polynomial in $h_{\underline{M}\bar{N}}$ and $d$ with eight derivatives, 
all indices being contracted with $P$ or $\bar P$. The deformation $\Delta_\xi$ starts at cubic order in fields, 
\be\label{DeltaAnsatz}
 \delta_\xi h_{\underline{M}\bar{N}}\Big|_{\gamma}=\gamma\,\Delta^{(3)}_\xi h_{\underline{M}\bar{N}}+\cdots\;,\qquad 
 \delta_\xi d\,\Big|_{\gamma}=\gamma\,\Delta^{(3)}_\xi d+\cdots\;,
\ee
with $\Delta^{(3)}_\xi$ the most general cubic expression in fields, linear in $\xi^M$, with seven derivatives. 
Writing $\delta{\cal L}_0\simeq\delta h_{\underline{M}\bar{N}}\,{\cal E}^{\underline{M}\bar{N}}+\delta d\;{\cal E}$, where $\simeq$ denotes 
equality up to total derivatives, the condition of gauge invariance at order $\gamma$ and quartic order in fields then reads  
\be\label{quinticNoether}
 \delta^{(1)}_\xi L_4+\delta^{(0)}_\xi L_5+\Delta^{(3)}_\xi h_{\underline{M}\bar{N}}\,{\cal E}^{(1)\underline{M}\bar{N}}
 +\Delta^{(3)}_\xi d\;{\cal E}^{(1)}\;\simeq\;0\;, 
\ee
where ${\cal E}^{(1)}$ denote the linearized field equations. 
This is a linear system for the unknown coefficients in $L_5$ and $\Delta^{(3)}$, which is far too large to be solved by hand. 
It was set up and solved exactly by an AI system. 
We find that (\ref{quinticNoether}) admits a solution. Apart from terms fixed by $L_4$ (the quintic part of its background 
independent completion), see Sec.~3, $L_5$ consists of about 5.4k monomials in which all five fields are differentiated. 
The explicit expressions are too long to be displayed here and are provided in machine-readable form in \cite{github}.

The quintic order is precisely the order at which the no-go results of \cite{Hronek:2020xxi} arise: 
in the flux formulation, where generalized diffeomorphisms are undeformed and only the double Lorentz transformations of 
the generalized frame receive corrections, the quartic couplings cannot be completed at quintic order. 
The existence of the solution of (\ref{quinticNoether}) shows that this obstruction is not a property of the $\zeta(3)$ corrections 
but of the formalism: the deformation $\Delta_\xi$ of generalized diffeomorphisms 
might not be traded for a deformation of double Lorentz transformations, as assumed in \cite{Hronek:2020xxi}. 
However, our results appear to be in direct contradiction with the more recent no-go claims in \cite{Hsia:2024kpi}.

\section{Background independent generalized metric formulation}

We now explain why the obstruction to a generalized metric formulation established to first order in $\alpha'$ 
\cite{Hohm:2016lge,Hohm:2016yvc} does not arise here. 
The gauge algebra takes the form 
\be\label{algebra}
 \big[\delta_{\xi_1},\delta_{\xi_2}\big]=-\delta_{[\![\xi_1,\xi_2]\!]}\;, 
\ee
with $[\![\xi_1,\xi_2]\!]$ given by the C-bracket $[\xi_1,\xi_2]_C$ \cite{Hull:2009zb} to lowest order. 
To the order relevant for the cubic theory the perturbative gauge algebra is field independent. 
At order $\alpha'$ it receives corrections of the schematic form $\alpha'\,\partial\xi_1\,\partial\partial\xi_2$, which cannot be removed 
by duality covariant field and parameter redefinitions, and which are either background independent, as in \cite{Hohm:2013jaa}, 
or background dependent, as for the bosonic and heterotic string \cite{Hohm:2014xsa}. In the first case the perturbative algebra 
can be taken as an ansatz for the full gauge algebra, which indeed turns out to be consistent. 
In the second case the background generalized metric must at least 
be promoted to the full generalized metric, which need not be consistent with the Jacobi identity at higher order in fields, 
and in fact is not \cite{Hohm:2016lge,Hohm:2016yvc}. These first-order $\alpha'$ corrections are instead captured by a frame-like formalism in which 
the frame transformations receive a generalized Green-Schwarz deformation \cite{Hohm:2016lge,Hohm:2016yvc,Marques:2015vua}.

For the $\zeta(3)$ corrections there are no cubic couplings at order $\gamma$, as is manifest in 
(\ref{alpharimecubeeee}) and (\ref{quarticDFTalphaprime}), so that the gauge algebra relevant for the cubic theory is undeformed. 
The deformation of the gauge transformations starts at cubic order, see (\ref{DeltaAnsatz}), and the deformation of the bracket 
starts at quadratic order in fields: 
\be\label{bracketdef}
 [\![\xi_1,\xi_2]\!]=[\xi_1,\xi_2]_C+\gamma\,\Lambda(\xi_1,\xi_2)\;,\qquad \Lambda={\cal O}(h^2)\;. 
\ee
The question is then only whether $\Lambda$ can be expressed in terms of the full generalized metric, consistently with the 
Jacobi identity. We have found such an expression explicitly, for which the gauge transformations close off shell according to
(\ref{algebra}), (\ref{bracketdef}). Moreover, as in the two-derivative theory, parameters of the form $\xi^M=\partial^M\chi$ are trivial:
the deformations of the gauge transformations vanish identically for them,
\be\label{trivialpar}
 \Delta^{(3)}_{\partial \chi}h_{\underline{M}\bar{N}}=0\;,\qquad \Delta^{(3)}_{\partial\chi}d=0\;.
\ee
Since the bracket is field dependent, the Jacobi identity for the commutators of gauge transformations implies that the Jacobiator
\be\label{Jacobiator}
 J^M(\xi_1,\xi_2,\xi_3):=\sum_{\rm cyc}\Big([\![\xi_1,[\![\xi_2,\xi_3]\!]]\!]-\delta_{\xi_1}[\![\xi_2,\xi_3]\!]\Big){}^M
\ee
acts trivially on the fields, where the sum is over cyclic permutations of the three parameters and $\delta_{\xi_1}$ acts on the fields inside the bracket.
We find that, as for the C-bracket \cite{Hull:2009zb}, it is a trivial parameter of the above form,
\be\label{Nijenhuis}
 J^M=\partial^M\big(N_C+\gamma\,N\big)\;,
\ee
where $N_C$ is the corresponding scalar of the C-bracket, and the field dependent `Nijenhuis scalar' $N(\xi_1,\xi_2,\xi_3)$ starts at linear order in fields. We have determined $N$ explicitly in its parts with up to four differentiated fields.
The perturbative bracket $\Lambda$ and the scalar $N$ to lowest order in fields are given explicitly in the supplemental material \cite{github}.

The action in terms of the generalized metric and dilaton takes the form 
\be\label{fullaction}
 S=\int d^{2D}X\;e^{-2d}\,\Big[R({\cal H},d)+\gamma\,\big({\cal A}_4+{\cal A}_5+{\cal A}_6+{\cal A}_7+{\cal A}_8\big)\Big]\;, 
\ee
where $R({\cal H},d)$ is the generalized scalar curvature of the two-derivative theory \cite{Hohm:2010jy,Hohm:2010pp}. 
We normalize the ${\cal A}_p$ such that ${\cal A}_4=t_8t_8{\cal R}^4+{\cal O}(h^5)$, in agreement with (\ref{alpharimecubeeee}).
Each ${\cal A}_p$ is an $O(D,D)$ invariant polynomial with eight derivatives in which exactly $p$ factors of ${\cal H}_{MN}$ 
or $d$ carry derivatives, the indices being contracted with the projectors ${\cal P}=\frac{1}{2}({\bf 1}-{\cal H}\eta^{-1})$ and 
$\bar{\cal P}=\frac{1}{2}({\bf 1}+{\cal H}\eta^{-1})$ built from the full generalized metric. Since all factors other than the projectors 
carry at least one derivative, the expansion terminates at $p=8$. 
The action is invariant under the $\mathbb{Z}_2$ symmetry that exchanges ${\cal P}$ and $\bar{\cal P}$, 
which acts on the component fields as $b_{\mu\nu}\rightarrow -b_{\mu\nu}$. 
${\cal A}_4$ and ${\cal A}_5$ reproduce the perturbative couplings of Sec.~2, and 
up to the exchange of left and right projections the corrections contain about 570k monomials. The gauge transformations are 
\be\label{fulltrafo}
 \delta_\xi{\cal H}_{MN}={\cal L}_\xi{\cal H}_{MN}+2\gamma\,{\cal P}_{(M}{}^{K}\,\bar{\cal P}_{N)}{}^{L}\,X_{KL}\;,\qquad 
 \delta_\xi d={\cal L}_\xi d+\gamma\,\Delta_\xi d\;,
\ee
where ${\cal L}_\xi$ denotes the generalized Lie derivative (\ref{genmetrgauge}), and $X_{KL}$ and $\Delta_\xi d$ are linear in $\xi^M$, 
with seven derivatives and between three and five differentiated fields. 
The projection in (\ref{fulltrafo}) guarantees that the constraint ${\cal H}\eta^{-1}{\cal H}=\eta$ is preserved. 
In the scheme adopted to present the supplemental material \cite{github} the dilaton transformation is corrected, $\Delta_\xi d\neq0$, but a scheme with 
$\Delta_\xi d=0$ to all orders exists as well. 
The gauge transformations (\ref{fulltrafo}) close off shell according to (\ref{algebra}), (\ref{bracketdef}), 
with an explicit $\Lambda$ that is built from ${\cal H}$, $d$ and the parameters and contains terms with two to six differentiated fields. 
Finally, $X_{KL}$ and $\Delta_\xi d$ vanish identically for $\xi^M=\partial^M\chi$, exactly as in the two-derivative theory.

The full generalized metric action (${\cal A}_4,\dots,{\cal A}_8$), the corrections $X_{KL}$ and $\Delta_\xi d$ to the generalized diffeomorphisms,
the bracket $\Lambda$ and the Nijenhuis scalar $N$ are provided in \cite{github}.
All statements of this section are polynomial identities in ${\cal H}_{MN}$, $d$, the gauge parameters and their derivatives,
subject to the strong constraint and valid for any $D$. They were established in the construction by exact symbolic computation,
separately for each number of differentiated fields: the gauge invariance of (\ref{fullaction}) up to total derivatives (four to eight),
the vanishing of $X_{KL}$ and $\Delta_\xi d$ for $\xi^M=\partial^M\chi$, the off shell closure (\ref{algebra}), (\ref{bracketdef}) (two to six),
and the relation (\ref{Nijenhuis}) (one to four). These are all the orders that occur, except for (\ref{Nijenhuis}),
whose parts with five or more differentiated fields remain to be computed.
In addition, we verified the main statements independently, with a program that shares no code with the construction.
It evaluates both sides of an identity, in exact arithmetic, on explicit field configurations satisfying the strong constraint;
identities that hold up to total derivatives are tested with plane waves whose momenta add up to zero.

Given ${\cal A}_4$, gauge invariance determines the action (\ref{fullaction}) uniquely, up to field redefinitions and total derivatives. 
Its relation to string theory can thus be tested beyond the quartic couplings. 
Expanded around flat space, (\ref{fullaction}) yields the same four- and five-point tree-level amplitudes for the NS-NS fields 
as the effective action of \cite{Garousi}. Upon setting $\tilde{\partial}^{\mu}=0$ it agrees with that action off shell, 
up to field redefinitions and total derivatives, to quintic order in fields, and on solutions of the two-derivative field equations beyond. 
On such solutions, with up to eight plane waves, it also agrees with the parity-even NS-NS couplings of \cite{Herderschee:2026aub}. 
For fields depending only on time it reduces to the $O(d,d)$ invariant cosmological action with the coefficients of type II string theory \cite{Codina:2020kvj}. 
Finally, by field redefinitions the resulting supergravity action can be brought to a minimal form in terms of the Riemann tensor 
of the connection with torsion and the field strength $H$ of the B-field, which is also provided in \cite{github}.

\section{Conclusion and Outlook}  
	
In this letter we reported on an AI-generated construction of a generalized metric formulation of 
double field theory for the `transcendental' $\alpha^{\prime \,3}\zeta(3)$ corrections of string theory, 
which previous studies claimed to be obstructed to quintic order in fields \cite{Hronek:2020xxi,Hsia:2024kpi}.
The no-go results in \cite{Hronek:2020xxi} are circumvented by allowing the generalized diffeomorphisms of double field theory 
to be $\alpha'$ corrected. Instead with \cite{Hsia:2024kpi} we find an incompatibility. 

Our results resolve an important conceptual puzzle concerning the extent 
to which fundamental dualities of string theory such as T-duality can be made manifest at the level of the 
full (untruncated) spacetime action. Having established explicitly that this is indeed possible, as expected 
on general string-theoretic grounds, the next step is to revisit the geometrical and mathematical foundations 
of double field theory. The solution reported on here was found by a brute-force Noether procedure. 
It would be desirable to generalize the geometrical formalism of two-derivative DFT so it captures 
higher-derivative corrections and encodes $\alpha'$ corrected gauge transformations, possibly upon introducing 
further fields with novel gauge transformations.

\subsection*{Acknowledgements} 

We thank Barton Zwiebach for discussions and Victor Ivo for sharing the key 
results of \cite{Herderschee:2026aub} before submission. DM and APG acknowledge support from Consejo Nacional de Investigaciones Cient\'ificas y T\'ecnicas (CONICET) and Universidad de Buenos Aires (UBA).

\end{document}